\documentclass[%
 aip,
 amsmath,amssymb,
 reprint,%
]{revtex4-1}

\usepackage{graphicx}
\usepackage{dcolumn}
\usepackage{bm}

\usepackage[utf8]{inputenc}
\usepackage[T1]{fontenc}
\usepackage{mathptmx}
\usepackage{etoolbox}
\usepackage{caption}
\usepackage{subcaption}
\usepackage{physics}
\usepackage{siunitx}
\usepackage{color}
\usepackage{cancel}

\usepackage{xr}

\makeatletter
\newcommand*{\addFileDependency}[1]{
\typeout{(#1)}
\@addtofilelist{#1}
\IfFileExists{#1}{}{\typeout{No file #1.}}
}\makeatother

\makeatletter
\def\@email#1#2{%
 \endgroup
 \patchcmd{\titleblock@produce}
  {\frontmatter@RRAPformat}
  {\frontmatter@RRAPformat{\produce@RRAP{*#1\href{mailto:#2}{#2}}}\frontmatter@RRAPformat}
  {}{}
}%
\makeatother
\begin{document}


\title[Wigner crystals for WCA-Yukawa fluids]{Wigner crystals for WCA-Yukawa fluids}

\author{Achille Giacometti}
\affiliation{Dipartimento di Scienze Molecolari e Nanosistemi, 
Universit\`{a} Ca' Foscari di Venezia
Campus Scientifico, Edificio Alfa,
via Torino 155,30170 Venezia Mestre, Italy}
\affiliation{European Centre for Living Technology (ECLT)
Ca' Bottacin, 3911 Dorsoduro Calle Crosera, 
30123 Venice, Italy}
\email[]{achille.giacometti@unive.it}
\author{Flavio Romano}
\affiliation{Dipartimento di Scienze Molecolari e Nanosistemi, 
Universit\`{a} Ca' Foscari di Venezia
Campus Scientifico, Edificio Alfa,
via Torino 155,30170 Venezia Mestre, Italy}
\email[]{flavio.romano@unive.it}

\date{\today}

\begin{abstract}
Using a variety of different numerical techniques, the phase diagram of a WCA-Yukawa fluid is studied as a function of the screening length, concentration, and interaction strength. The WCA-Yukawa fluid is formed by charged spheres moving under a combined WCA potential, providing steric hindrance, and a Yukawa potential effectively accounting for the solvent effect as well as the presence of both salt and counterions.
The phase diagram of the WCA fluid for uncharged spheres is preliminary studied to validate the approach. A Wigner BCC crystal phase is identified in the regime of low screening, low density and strong repulsions that eventually turns into a FCC phase at higher densities or screening. Unlike the latter, the Wigner crystal phase is stabilized by both a low energy, due to the relative large distance between charged particles, and by the high translational and vibrational entropy allowed by the relative freedom in this particular crystal phase. This Wigner phase has been observed in colloidal experiments.
\end{abstract}

\maketitle

%
\section{Introduction}
\label{sec:introduction}
Wigner crystal refers to the original prediction by Wigner \cite{Wigner1934} that in an electron gas the mutual repulsion between particles may overwhelm the kinetic energy under low density conditions, leading to crystallization. While in three dimensions this balance is disadvantaged, it becomes favorable in two dimensions~\cite{Giuliani2008} as indicated by quantum Monte Carlo simulations \cite{Tanatar1989,Drummond2009} and by recent experiments \cite{Xiang2025,Joy2025}. 

Wigner crystals also exist in the colloidal domain, where their behavior can be conveniently studied by optical and electronic microscopy, as well as light scattering. In this case, the competition is between the confining Coulomb repulsions and the configurational entropy that disfavours confinement. A key difference with the electron gas hinges on the mesoscopic size of the colloidal particles that are suspended in a microscopic fluid that provides an effective interaction between colloids mediated by the solvent particles. Unlike the electron gas, in colloidal systems Wigner crystals are observed even in three dimensions \cite{Russell2015} using poly-methyl-methaxcrylate (PMMA) suspended in a nonpolar solvent mixture of decahydronaphthalene and tetrachlororthylene. Using confocal microscopy, the system  was observed to be fluid at $10 \%$ of volume fraction but to form  BCC crystal at $16\%$ of volume fraction \cite{Russell2015}. Other experimental techniques can be exploited to form crystal structures from charged particles in a controlled way~\cite{Leunissen2005,Leunissen2008_I,Leunissen2008_II}.

The presence of anisotropy, either in the shape of the colloids or in the interactions, adds another layer of complexity to the system. A particularly interesting case is provided by a suspension of \textit{fd}-viruses, that can be seen as highly charged rod-like colloids with a length-to-diameter ratio of the order of $10^2$. In the presence of variable salt concentration, a recent experiment supported by numerical simulations \cite{Anop2025} highlighted the onset of a Wigner crystal in the region of low screening and low concentration.
The simulations performed in this study exploited an effective potential combining a soft hard core modeled via a shifted Lennard-Jones potential, frequently referred to as Weeks-Chandler-Anderson (WCA) potential \cite{Weeks1971} with a Yukawa potential whose parameters could be selected to match the experiment \cite{Anop2025}. As a fluid of rods effectively behaves as a two-dimensional system, a natural question arising from this study is the dimensionality dependence of the driving force leading to the Wigner crystal. 

The aim of the present study is to address this point. To this aim, we use the same effective potential used in the case of the suspension of charged rods \cite{Anop2025} to study a suspension of spheres subject to the aforementioned combined WCA-Yukawa potential. \textcolor{black}{While a few past studies of similar systems are in the literature \cite{Hynninen2003,deJager2022}}, the present study addresses specific points that were not discussed before. Using a variety of different techniques, we will first study the phase diagram of the WCA fluid that we use to benchmark our numerical approach, and then we will turn our attention to the full combined WCA-Yukawa fluid.

The remainder of the manuscript is organized as follows. Section \ref{sec:models} outlines the different models and methods used in this study. Section \ref{sec:results} first reports the phase diagram of the WCA fluid as a function of temperature and volume fraction and then its extension to the WCA-Yukawa fluid. Section \ref{sec:conclusions} wraps up the key messages and outlines the future work.
\section{Models and Methods}
\label{sec:models}
\subsection{Model potentials}
\label{subsec:potential}
The hard-sphere potential for a fluid of spheres having a diameter of $D$ is 
\begin{equation}
\label{sec1:eq1}
\Phi_{\text{HS}}\left(r\right) = \begin{cases}
+ \infty \qquad r< D & \\
0 \qquad r>D &\\
\end{cases}
\end{equation}
This potential can be conveniently used for Monte Carlo (MC) calculations \cite{Allen2017} but not for Molecular Dynamics (MD) calculations that require smooth potentials. A convenient and frequently used alternative is the Weeks-Chandler-Andersen (WCA) potential \cite{Weeks1971,Earl2001}, a cut and shifted Lennard-Jones pair potential with the form 
\begin{equation}
\Phi_{\text{WCA}}\left(r\right)=\begin{cases}
4\epsilon\left[\left(\frac{D}{r}\right)^{12} - \left(\frac{D}{r}\right)^6 + \frac{1}{4}\right]\,,\quad \,\frac{r}{D} \leq \sqrt[6]{2} &\\
0, \qquad \frac{r}{D} > \sqrt[6]{2}&
\end{cases}
\label{sec1:eq2}
\end{equation}
where $r$ is the distance between two particles and $\epsilon > 0$ is the unit of energy and the particles' diameter $D$ will be used as the unit of distance. $\Phi_{\rm WCA}$ is a soft repulsive potential that penalizes overlaps allowing to model steric interactions for MD.  $\epsilon>0$ is the characteristic repulsive energy penalizing the overlap between spheres which will define the reduced temperature $T^{*}=k_B T/\epsilon$ ($k_B$ being the Boltzmann constant) that will be used throughout the manuscript.

Another possibility is the Pseudo-Hard-Sphere (PHS) potential 
\begin{equation}
\Phi_{\text{PHS}}\left(r\right)=\begin{cases}
50 \left(\frac{50}{49}\right)^{49}\epsilon\left[\left(\frac{D}{r}\right)^{50} - \left(\frac{D}{r}\right)^{49} \right]+\epsilon\,,\quad \,\frac{r}{D}< \left(\frac{50}{49}\right) &\\
0, \qquad \frac{r}{D} > \left(\frac{50}{49}\right) &
\end{cases}
\label{sec1:eq3}
\end{equation}
that was proposed \cite{Jover2012} as a continuous potential more closely mimicking the hard-sphere potential. 
As shown in Figure S1 in SI, $\Phi_{\text{WCA}}(r)/(k_B T$) tends to a step function in the $T \to 0$ limit, whereas $\Phi_{\text{PHS}}(r)/(k_B T)$ closely approximates it even at $T^{*}=1$. Note that in both cases lowering $T^{*}$ is tantamount to increasing the repulsive energy $\epsilon$.

Screened electrostatic interactions are modeled using a Yukawa potential 
\begin{eqnarray}
  \Phi_{\text{Yukawa}}\left(r \right) &=& 
  \frac{Z^2 e^2}{\varepsilon_r \left(1+k_D \frac{D}{2} \right)^2} \frac{e^{-k_D \left(r-D \right)}}{r}
\label{sec1:eq4}
\end{eqnarray}
with $Ze$ the total charge of a single particle, $\varepsilon_r$ the relative dielectric constant ($1$ in vacuum), and the Debye wave number $k_D$ accounting for both the presence of salt and counterions in the solution \cite{Tuinier2011}. The value of $k_D$ can be matched to represent the experimental conditions, as was done for charged rods in solutions \cite{Anop2025}. In this case, decreasing the temperature is equivalent to increasing the valence $Z$ (referred to as "charge" in the rest of the manuscript), which controls the strength of the Yukawa repulsion.

The study of screened charged spheres can then be accomplished using the effective combined potential
\begin{eqnarray}
\label{sec1:eq5}
    \Phi_{\text{EFF}}\left(r\right) &=& \Phi_{\text{WCA}}\left(r\right) + \Phi_{\text{Yukawa}}\left(r\right)
\end{eqnarray}
matched so that the potential and its derivative are continuous at the crossing. 

Figure S1 in SI displays both the Debye wave number $k_D$ and the temperature dependence of this combined potential.

For future reference, we also introduce the Yukawa and total energies as:
\begin{eqnarray}
\label{sec1:eq6a}
E_{\text{Yukawa}} &=& \frac{1}{2} \sum_{i=1}^{N} \sum_{j\ne i}  \Phi_{\text{Yukawa}}\left(r_{ij}\right) \\
\label{sec1:eq6b}
E &=& \frac{1}{2} \sum_{i=1}^{N} \sum_{j\ne i}  \Phi_{\text{EFF}}\left(r_{ij}\right)
\end{eqnarray}
respectively.

\subsection{Methods}
\label{subsec:methods}
Consider a fluid formed by $N$ spheres constrained in a box of volume $V$ and in contact with a thermal bath kept at a temperature $T$. We introduce the number density $\rho=N/V$ and the volume fraction $\eta$ which, for spheres of diameter $D$ is $\eta=\rho \pi D^3/6$
The phase behaviour of the system will be analyzed using the radial distribution function defined as
\begin{eqnarray}
  \label{sec1:eq6}
  g\left(r\right) &=& \frac{1}{4\pi r^2 N } \left \langle \frac{1}{\rho}\sum_{i\ne j} \delta\left(r-r_{ij}\right) \right \rangle
\end{eqnarray}
where $r_{ij}= \vert \mathbf{r}_{ij} \vert = \vert \mathbf{r}_{j}-\mathbf{r}_{i} \vert$, and where $\langle \ldots \rangle$ represents the thermal average.

To compute the instantaneous pressure in  MC-NVT simulations, we have used the virial equation of state ($\beta = 1/k_B T$)
\begin{eqnarray}
\label{sec1:eq7}
\frac{\beta P}{\rho} &=& 1-\frac{2\pi}{3} \rho \beta \int_{0}^{+\infty} dr~ \frac{d\Phi\left(r\right)}{dr} r^3 g\left(r\right)
\end{eqnarray}
which, in the case of HS potential, becomes
\begin{eqnarray}
\label{sec1:eq8}
\frac{\beta P}{\rho} &=& 1+ 4 \eta g\left(D^{+}\right)
\end{eqnarray}
where $D^{+}$ is the limit of $r \to D$ from $D>r$.

Another quantity that will be used in the analysis of the data is the Barker-Henderson effective diameter \cite{Barker1976}
\begin{eqnarray}
\label{sec1:eq9}
\sigma_{\text{BH}} &=& \int_{0}^{+\infty} dr~ \left[1 - e^{-\beta \Phi\left(r\right)}\right]
\end{eqnarray}
which in the HS case coincides with the actual sphere diameter $D$ but will be a relevant length scale for the combined WCA-Yukawa potential defined in Eq.(\ref{sec1:eq5}). 

To identify the onset of a crystalline structure, we use the bond-orientational order parameters \cite{Steinhardt1983,Lechner2008} associated with the spherical harmonics $Y_{lm}(\theta(\mathbf{r}),\phi(\mathbf{r}))$, where $\theta(\mathbf{r})$ and $\phi(\mathbf{r})$ are the polar and azimuthal angles of the bond of two particles separated by $\mathbf{r}$ with respect to an arbitrary fixed reference frame. From these quantities, it proves convenient to define the complex vector
\begin{eqnarray}
\label{sec1:eq10}
Q_{lm} &=& \frac{1}{N} \sum_{i=1}^N \frac{1}{N_b\left(i\right)} \sum_{j=1}^{N_b\left(i\right)} Y_{lm}\left(\theta\left(\mathbf{r}_{ij}\right),\phi\left(\mathbf{r}_{ij}\right)\right) 
\end{eqnarray}
where $N_b(i)$ is the number of nearest-neighbors of a particle located at position $\mathbf{r}_i$, and $N$ is the total number of particles. The bond-orientational order parameters are then 
\begin{eqnarray}
\label{sec1:eq11}
Q_l &=& \sqrt{\frac{4\pi}{2l+1} \sum_{m=-l}^{l} \left \vert Q_{lm} \right \vert^2}
\end{eqnarray}
where an average over many different configurations is implicitly understood. In practice, $Q_4$ and $Q_6$
are the most useful quantities for distinguishing a fluid from a crystal and, to a lesser extent, discriminating between different crystals for the lattices relevant for this work, i.e, BCC and FCC. 

Two different approaches for this computation are possible. In the first, a cut-off range $r_{\text{cut-off}}$ is defined and in the evaluation of the number of nearest-neighbors $N_b(i)$ of a given sphere $i$ ($i=1,\ldots,N$) only those spheres whose distance with the $i$-th sphere is smaller or equal to $r_{\text{cut-off}}$ are included.
This has the disadvantage of being strongly dependent on the value of $r_{\text{cut-off}}$ which, in turn, depends strongly on the packing condition (i.e. on $\eta$) and on the range of the interactions (i.e. on $k_D$ in the present case). An alternative, and frequently used, procedure is to take in all cases the 12 closest neighbors of each sphere irrespective of their distance. This has the disadvantage of giving somewhat unrealistic values of low density configurations in the fluid phase but has the counterbalancing advantage of being independent on the cut-off value. Both procedures will be followed and contrasted with one another.

Typical values \cite{Wang2005} are $Q_4 \approx 0.08$ and $Q_6 \approx 0.50$ for BCC, $Q_4 \approx 0.10$ and $Q_6 \approx 0.48$ for HCP, and $Q_4 \approx 0.19$ and $Q_6 \approx 0.57$ for FCC (see Figure S2 in SI).   

Visual snapshots were obtained using the Ovito software \cite{Stukowski2010} which includes a structural identification tool via polyhedral template matching \cite{Larsen2016}. 

\subsection{Direct fluid-solid coexistence}
\label{subsec:direct}
To compute a starting point for the coexistence line between the fluid and the solid phases, we exploited the direct coexistence method by Ladd and Woodcock \cite{Ladd1977} (see Ref. \cite{Vega2008} for a review). 

Briefly, the direct coexistence method involves building an interface between two phases in the same simulation box and following the trajectory in the $NPT$ ensemble until the transformation into one of the two phases is either complete or deemed irreversible. By changing one of the parameters (in our case, the pressure orthogonal to the interface), it is possible to bracket its coexistence value down to very good accuracy. During the preparation of the interface, care must be taken not to introduce a systematic bias and to ensure that the simulated system is large enough to contain enough particles of each of the two phases that start close to equilibrium. For this particular model, using a total of about 16000 particles has proven to be very effective, allowing us to pinpoint the coexistence pressure $P_{\rm coex}$ within a fraction of a percent.
\subsection{Gibbs-Duhem integration}
\label{subsec:Gibbs}
Rather than repeating the above procedure for many different state points, it proves convenient to proceed to a numerical integration of the Clapeyron equation to trace out the coexistence line, using the coexisting state point obtained via direct fluid-solid coexistence \cite{Kofke1993}. The method is known as Gibbs-Duhem integration and it is thoroughly reviewed for instance in Ref. \cite{Vega2008}.

We then performed numerical integration of the relevant Clausius-Clapeyron equation starting from a coexistence point validated with the direct coexistence method. We report data at constant $\Gamma = Z^2/(1 + k_D D/2)^2$ in reduced units and at constant $Z$.
To obtain initial estimates of a coexistence point, we first performed numerical integration of the Clausius-Clapeyron equation along $\Gamma$. By introducing the specific volume $v = V/N$ and the derivative of the system energy per particle (see Eqs. (\ref{sec1:eq6a}) and (\ref{sec1:eq6b})) with respect to $\Gamma$ as $q_{\Gamma} = (1/N)(\partial E / \partial \Gamma) = (1/N) (E_{\rm Yukawa} / \Gamma)$ (with the limiting value understood as $\Gamma\rightarrow 0$), one can write an equation that allows tracking the change in coexistence pressure as $\Gamma$ is varied at constant $k_D$ by measuring with equilibrium simulations the differences $\Delta v = \langle v\rangle_{II} - \langle v\rangle_I$ and $\Delta q_\Gamma = \langle q_\Gamma\rangle_{II} - \langle q_\Gamma\rangle_I$ between the two coexisting phases $I$ and $II$:
\begin{equation}
    \label{eq:dpdG}
    \left.\dfrac{\partial P}{\partial \Gamma}\right|_{k_D,N,\beta} = -\dfrac{\Delta q_\Gamma}{\Delta v}
\end{equation}
starting from the known liquid-FCC coexistence pressure of the WCA model ($\Gamma=0$), $P_{\rm coex} = 13.64$ at fixed $k_D D=5$ and $\beta=1/T^{*}=1$. Then we started liquid-BCC direct-coexistence simulations close to the liquid-FCC coexistence pressure at high $\Gamma$ (10 to 50), where the literature reports similar free energies between the two solid phases. Once the liquid-BCC coexistence pressure is found using direct coexistence, we used Eq.~\eqref{eq:dpdG} to trace the coexistence pressure along $\Gamma$. When the two liquid-solid coexistence lines meet, it means that the three Gibbs free energies (liquid, BCC, FCC) are the same, and a solid-solid coexistence line can be initiated from the intersection pressure.

Since our interest is to work out the phase diagram in the $(\eta, k_D)$ plane, we used the two coexistence lines $P_{\rm coex}(\Gamma; k_D D=5)$ to find the starting point and trace the coexistence pressure as a function of the inverse screening length $k$ at constant $\Gamma$ or $Z$. By introducing the derivative of the energy with respect to $k_D$
\begin{equation}
    \label{eq:dEdk}
    q_k = \frac{1}{N} \frac{\partial E}{\partial k_D} = \dfrac{1}{N}\sum_{i<j} \left(1-r_{ij}/D \right) \, \Phi_{\rm Yukawa}(r_{ij}) \:,
\end{equation}
the two relevant Clausius Clapeyron equations are:
\begin{equation}
\label{eq:dPdk1}
\left.\dfrac{\partial P}{\partial k_D}\right|_{\Gamma,N,\beta} = -\dfrac{\Delta q_k}{\Delta v}
\end{equation}
and
\begin{equation}
\label{eq:dPdk2}
\left.\dfrac{\partial P}{\partial k_D}\right|_{Z,N,\beta} = -\dfrac{\Delta q_k + (\partial \Gamma / \partial k)_D \Delta q_\Gamma}{\Delta v} = - \dfrac{\Delta q_k}{\Delta v} + \dfrac{2 \Gamma}{k_D D + 2}\dfrac{\Delta q_\Gamma}{\Delta v}\:.
\end{equation}
Equations~\eqref{eq:dpdG}, \eqref{eq:dPdk1}, and~\eqref{eq:dPdk2} can be used to trace the coexistence pressures for any combination of the parameters $\Gamma$, $k$, and $Z$, starting from a coexistence point. However, numerical integration has two sources of error that must be controlled: the finite step size in the control variable and the possibility that the evaluation of the relevant derivative is noisy. The second effect is particularly relevant for the present work, as the density difference between the two coexisting phases can be very small, comparable to the thermal fluctuations of the density of the two phases. A large relative error in the denominator makes the evaluation of the derivatives of the coexistence pressure quite challenging. To ensure that our results are robust, we used direct coexistence simulations to evaluate the coexistence pressures at several points along the reported coexistence lines.

\section{Results and Discussion}
\label{sec:results}
\subsection{Computational details}
\label{subsec:computational}
In the case of hard spheres, we have carried out both isochoric-isothermal (NVT) and isobaric-isothermal (NPT) Monte Carlo (MC) simulations, as well as NVT and NPT Molecular Dynamics (MD) using both the WCA potential (Eq.\ref{sec1:eq1}) and the PHS potential (Eq.\ref{sec1:eq2}). For MD simulations the LAMMPS suite package \cite{Plimpton1995} was used. In all cases we have used $N=4608$ spheres of diameter $D$ which is taken as the unit of length in the simulations, whereas $\epsilon$ will be taken as the unit of the energy.
The pressure has been  measured in Lennard-Jones units as $PD^3/\epsilon$  or scaled by the thermal energy  as $PD^3/k_B T$ for comparison with previous works, and the temperature  was measured in reduced units $T^{*}=k_B T/\epsilon$. 
For MC-NVT (hard spheres) we started with spheres located in a simple cubic box for volume fractions $\eta < 0.4$ and with spheres located in a FCC lattice for $0.40 \le \eta \le 0.74$. Here we have used $5 \times 10^7$ steps for equilibration and additional $5 \times 10^7$ steps as production runs. Each MC step included 10000 attempts to translate an arbitrary selected sphere. For WCA-NVT (soft spheres), we explored different reduced temperatures $T^{*}=k_B T/\epsilon$ from $1$ down to $0.025$, to mimic the putative approach to a hard-sphere potential. In all cases we started from the same initial conformation as for MC-NVT, slowly anneal it to the desired temperatures with $5 \times 10^7$ steps with a very small time step ($10^{-7}$) followed by $5 \times 10^7$ steps of equilibration at a prescribed temperature with a $10^{-3}$ time step and by $5 \times 10^7$ steps production run with the same temperature and time step. 
A radial cut-off $r_{\text{cut-off}}$ such that $k_D r_{\text{cut-off}} \ge 8$ was applied to the Yukawa potential Eq.(\ref{sec1:eq4}) sufficient to ensure vanishing interactions above this value.

For the direct coexistence, we used $17576$ particles initially divided into two separated box to equilibrate both the gas and the solid separately. The lattice parameters of the solid box were that pertaining to a FCC lattice.

\subsection{WCA fluid}
\label{subsec:wca}
\begin{figure}
    \centering
    \includegraphics[width=1.0\linewidth]{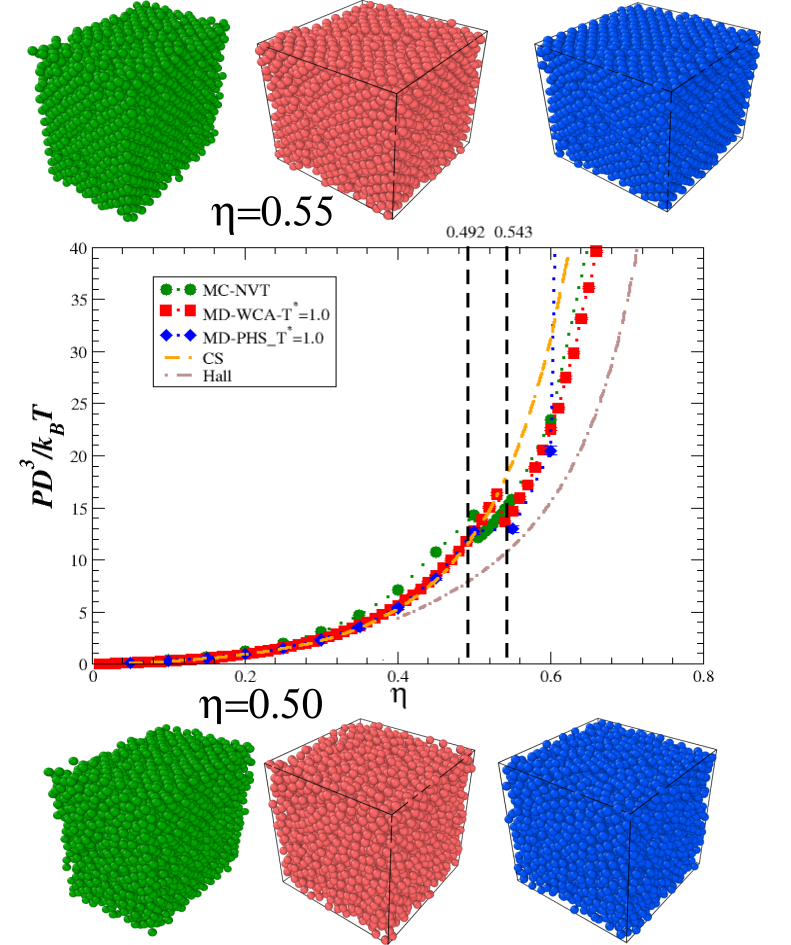}
    \caption{$PD^3/k_BT$ as a function of $\eta$ from MC-NVT simulations of hard-spheres, and from both MD-WCA and MD-PHS simulations at different temperatures from $T^{*}=1$. The Carnahan-Starling \cite{Carnahan1969} and the Hall \cite{Hall1972} approximations are also reported for comparisons. Snapshots of the obtained final structures are also reported for both $\eta=0.50$ (bottom, fluid phase) and $\eta=0.55$ (top, solid phase) from all three methods matching the color coding of the curves (green MC, red WCA, blue PHS). The two vertical dotted lines identify the expected region of coexistence $0.492 \le \eta \le 0.543$ \cite{Royall2024}.}
    \label{fig:fig1}
\end{figure}

Figure \ref{fig:fig1} reports the reduced pressure $PD^3/k_B T$ as a function of the volume fraction $\eta=\pi \rho D^3/6$ from MC simulations of hard spheres, and from WCA and PHS simulations of soft spheres at reduced temperature $T^{*}=1.0$.  
All these results can be bracketed by the Carnahan-Starling \cite{Carnahan1969} and the Hall \cite{Hall1972} equation of states for the fluid and solid branches respectively.

While it is true that the PSH potential in Eq.(\ref{sec1:eq2}) at $T^{*}=1.0$ more closely resembles the hard-sphere potential, results from WCA at $T^{*}=1$ are nearly indistinguishable from those from PHS at the same temperature. Hence, the WCA will be used henceforth to account for the steric interactions.

 Upon reducing the temperature, a significant increase of the pressure is clearly observed  in the WCA fluid. It has been argued \cite{Heyes2006} that this can be accounted for via the use of an effective diameter $D{\text{eff}}/D=2^{1/6}/(1+\sqrt{T^{*}})^{1/6}$ and hence a corresponding effective volume fraction $\eta_{\text{eff}}=\pi \rho D_{\text{eff}}^3/6$. Figure S3 in SI shows that this is indeed true up to intermediate volume fraction but falls short at higher densities.
 
\begin{figure}[htbp]
   \centering
    \begin{subfigure}[b]{0.48\textwidth}
        \centering
        \includegraphics[width=\linewidth]{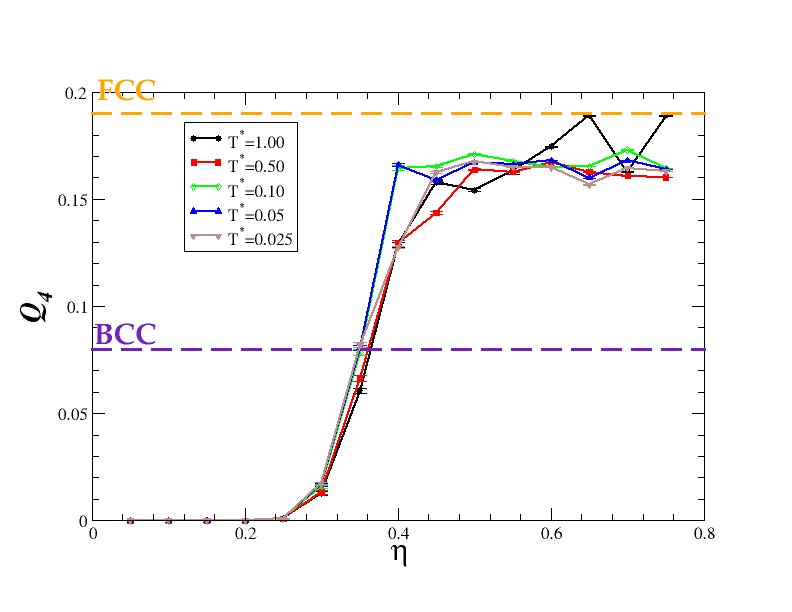}
        \caption{}
        \label{fig:Q4_vs_eta_diffT}
    \end{subfigure}
    \hfill
    \begin{subfigure}[b]{0.48\textwidth}
        \centering
        \includegraphics[width=\linewidth]{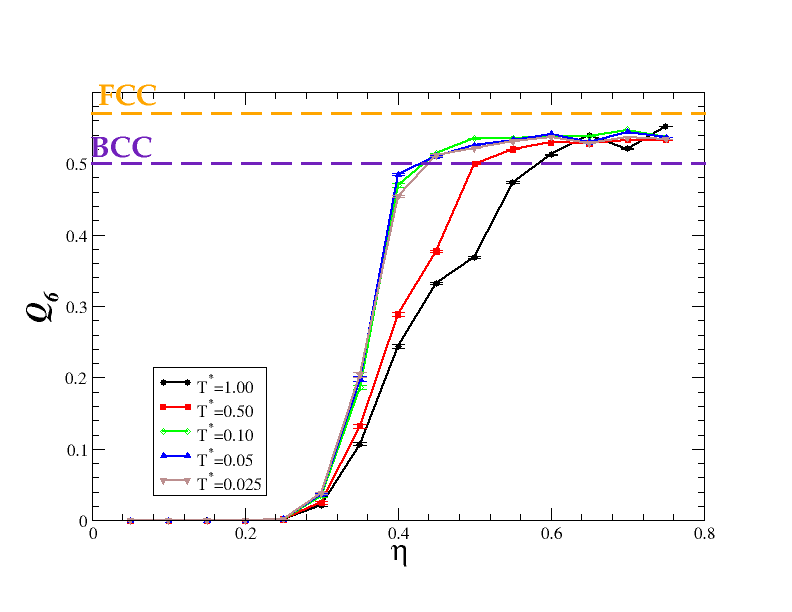}
        \caption{}
        \label{fig:Q6_vs_eta_diffT}
    \end{subfigure}
 \caption{Bond-orientational order parameters $Q_4$ (a) and $Q_6$ (b) as a function of $\eta$ for different values of the reduced temperature $T^{*}=1.0,0.5,0.1,0.05,0.025$ using the method of Ref. \cite{Lechner2008}. The expected boundaries for the onset of BCC and FCC are highlighted. The results from the calculation with a fixed cut-off are reported in Figure S4 of SI.}
    \label{fig:fig2}
\end{figure}

\begin{figure*}[htbp]
   \centering
    \begin{subfigure}[b]{0.48\textwidth}
        \centering
        \includegraphics[width=\linewidth]{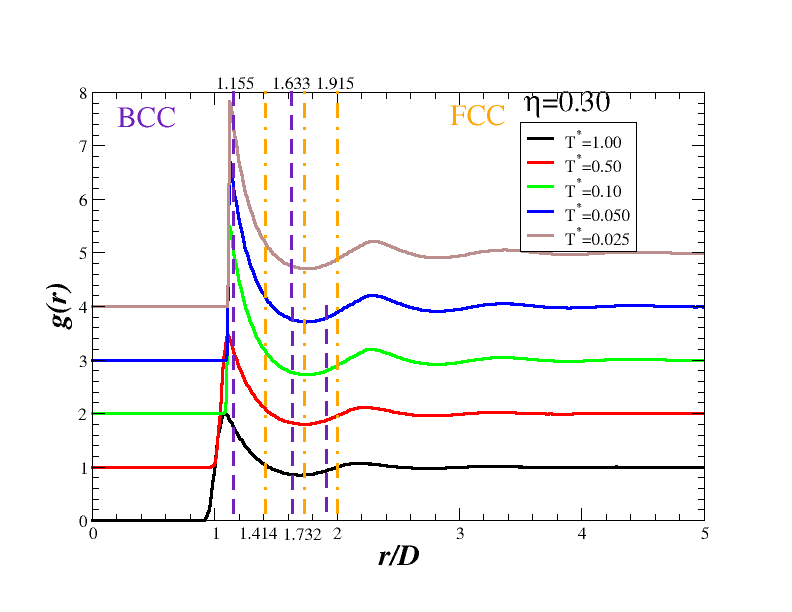}
        \caption{}
        \label{fig:rdf_eta0.30_diffT}
    \end{subfigure}
    \hfill
    \begin{subfigure}[b]{0.48\textwidth}
        \centering
        \includegraphics[width=\linewidth]{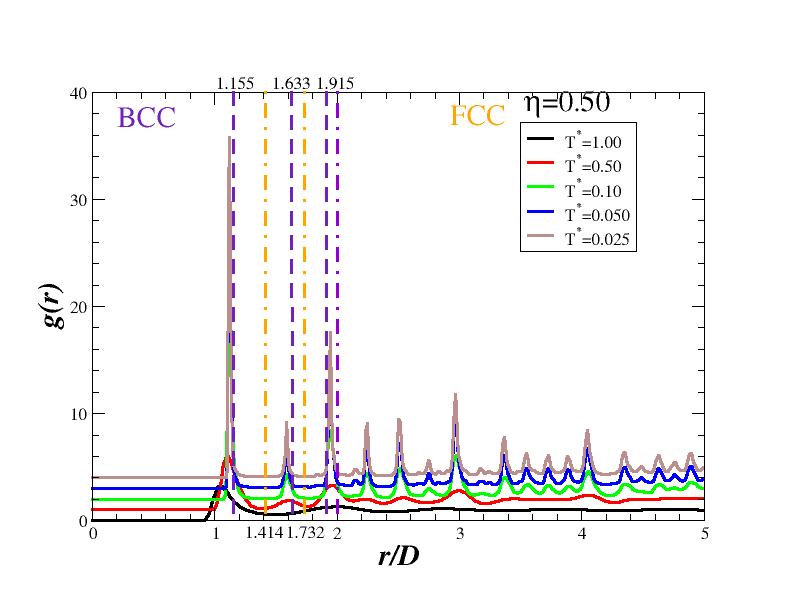}
        \caption{}
        \label{fig:rdf_eta0.50_diffT}
    \end{subfigure}
       \begin{subfigure}[b]{0.48\textwidth}
        \centering
        \includegraphics[width=\linewidth]{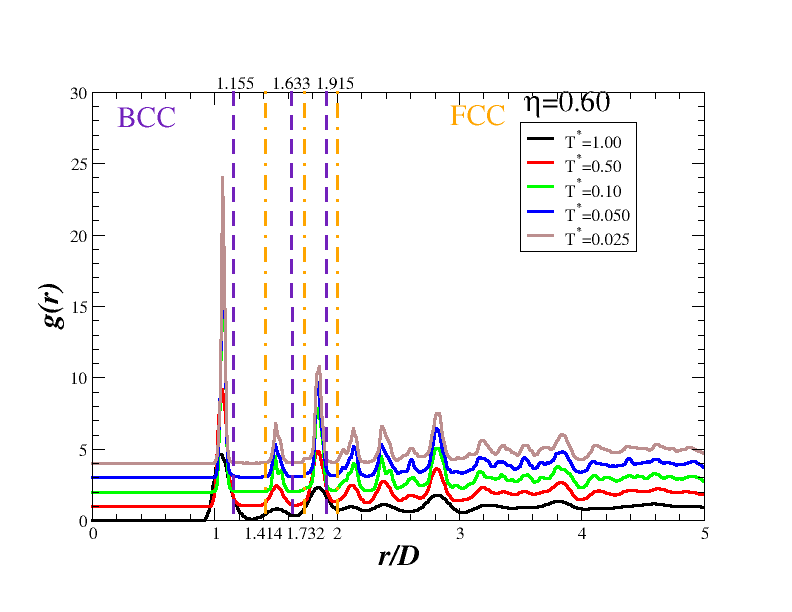}
        \caption{}
        \label{fig:rdf_eta0.60_diffT}
    \end{subfigure}
    \hfill
    \begin{subfigure}[b]{0.48\textwidth}
        \centering
        \includegraphics[width=\linewidth]{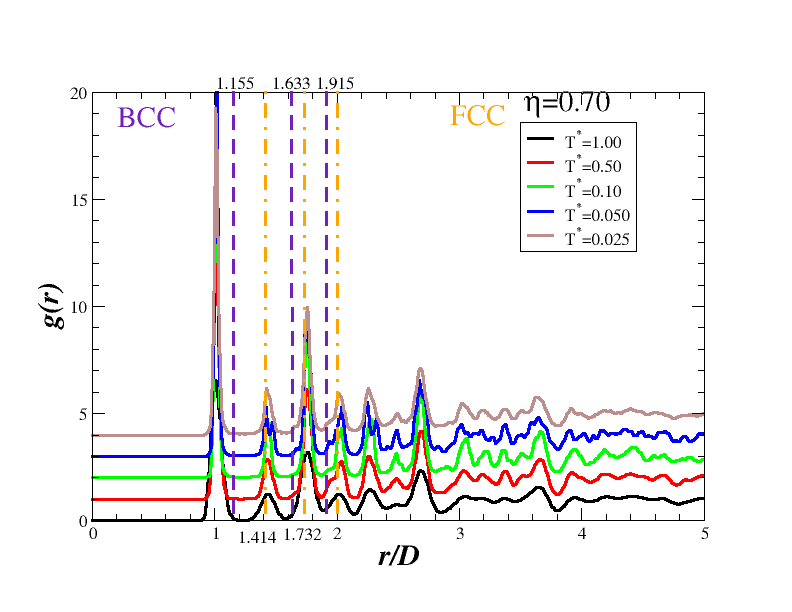}
        \caption{}
        \label{fig:rdf_eta0.70_diffT}
    \end{subfigure}
      \caption{Radial distribution function $g(r)$ as a function of $r/D$ for different temperatures $T^{*}=0.025,0.050,0.1,0.5,1.0$ and for four different volume fraction: one in the fluid phase ($\eta=0.30$ a) for all temperatures, one in the solid phase ($\eta=0.70$ b) for all temperatures, and two intermediate volume fraction ($\eta=0.50$ c) and $\eta=0.60$ d) where the system transforms from fluid to crystal upon cooling. Curves corresponding to different temperatures are shifted upward for easier visibility. Vertical dotted  and dashed-dotted lines indicate the expected first peaks of a BCC and FCC lattice, respectively.}  
    \label{fig:fig3}
    \end{figure*}

Several probes can be used to identify the onset of the crystal structure. A frequently used global order parameter hinges of the calculation of the bond-orientational order parameters $Q_4$ and $Q_6$ \cite{Steinhardt1983,Auer2001,Wang2005,Lechner2008} because they are known to be able to distinguish between fluid and crystal phases and even between different crystal phases. In particular \cite{Wang2005}, $Q_4 \approx 0.08$ and $Q_6 \approx 0.50$ for BCC,  and $Q_4 \approx 0.19$ and $Q_6 \approx 0.57$ for FCC (see Figure S2 in SI). 
Another useful probe of the freezing transition is given by the number of nearest-neighbors (NNN) which is expected to be approximately $8$ for BCC and $12$ for FCC lattices. Following recent literature in the field of hard spheres \cite{Royall2024}, in the following we will focus on the difference between BCC and FCC only. Care must be however exercised on the calculations of the bond-orientational order parameters, as there are two different ways of performing it. The first and original way is to count all nearest-neighbors included within a given cut-off length. In the second, the 12 nearest-neighbors are accounted for irrespective of their distance.
It is well established \cite{Lechner2008}, and reminded in Supplementary Information (see Figure S4 in SI), that the second method provides a more robust indicator for crystallization. This is indeed reported in Figure \ref{fig:fig2}.
The analysis of the radial distribution function (RDF) $g(r)$ confirms the results of the aforementioned order parameters. In the case of HS, FCC is known to be the stable phase but  BCC clusters are also known to appear during the nucleation process \cite{Ten1995}. Figure S5 in SI reports our results for the RDF for HS that align with those reported in the literature.
Figure \ref{fig:fig3} then reports the same calculation for the WCA potential at different temperatures, ranging from $T^{*}=1.0$ down to $T^{*}=0.025$. The choice of the volume fraction was dictated by the interest in comparing the results at different phases.

At $\eta=0.30$ (Figure \ref{fig:fig3} (a)) the system is in the fluid phase irrespective of the selected range of temperatures, and this is reflected by the characteristic fluid-like of the RDF with only the first two peaks significantly visible. At $\eta=0.50$ (Figure \ref{fig:fig3} (b)) the system is at the verge of a transformation but still in the fluid phase at $T^{*}=1.0$ and partially also at $T^{*}=0.50$. At lower temperatures $T^{*}=0.1, 0.05, 0,025$, characteristic solid-like peaks are clearly visible with peaks position closer to those pertaining to BCC rather than FCC.  For $\eta=0.60$ (Figure \ref{fig:fig3} (c)) all peaks referring to different temperatures appear to be in between those for a BCC and those for a FCC crystal, eventually transitioning to all FCC peaks at $\eta=0.70$ (Figure \ref{fig:fig3} (d)). These findings confirm those suggested by Fig. \ref{fig:fig2} with the appearance of a small BCC region between the fluid and the FCC phases, progressively broadening upon cooling down but eventually stabilizing at the lowest considered temperatures.  
\begin{figure}
    \centering
    \includegraphics[width=1.0\linewidth]{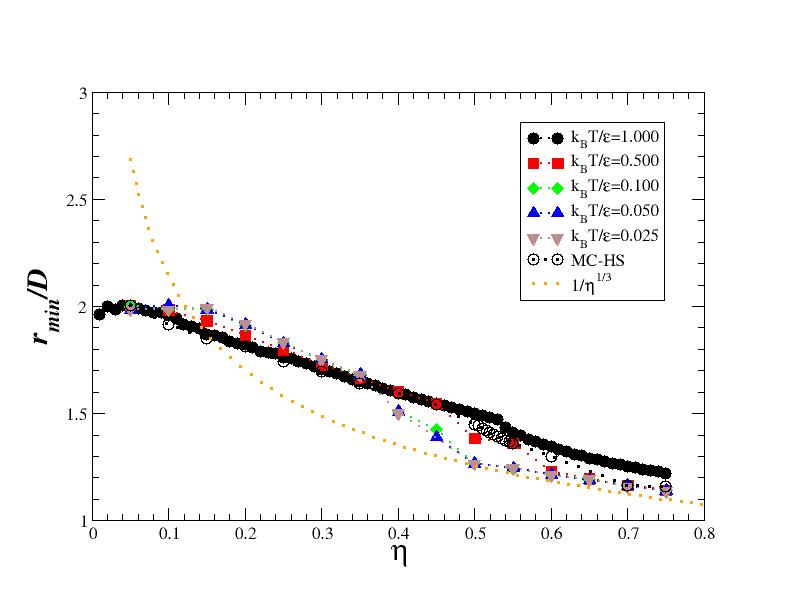}
    \caption{Location of the first minimum $r_{\text{min}}/D$ as a function of the volume fraction $\eta$ for WCA fluid different values of the reduced temperature $T^{*}=1.0,0.5,0.1,0.05,0.025$. The HS results are also plotted for comparison. The orange dotted line represents the $\eta^{-1/3}$ behavior.}
    \label{fig:fig4}
\end{figure}
 One important point emerging from this analysis is that the $T \to 0$ limit of the WCA temperature-volume fraction phase diagram is \textit{not} the HS counterpart, albeit the $T \to 0$ of the WCA potential is (see Figure S1 in SI). On cooling down, the freezing transition appears to occur at smaller and smaller volume fraction, as indicated by the comparison of both bond-ordering order parameters $Q_4$ and $Q_6$, but the $T^{*}=1.0$ WCA results for both $Q_4$ and $Q_6$, as well as the RDF, seem to match more closely the HS counterparts (see Figure S4 and S5 in SI) than those at $T^{*}=0.025$.  As already mentioned (see Figure \ref{fig:fig1}) the hard sphere phase diagram is dictated only by the volume fraction and is predicted to be fluid-like until $\eta \approx 0.50$ and make a transition to a FCC crystal above $\eta \approx 0.55$ with the possibility for the $\eta=0.55$ to present a BCC symmetry in view of finite-size \cite{Royall2024}, the exact values of these transitions being of not interest for the present study.  Paradoxically, this behavior is well captured by the WCA potential at the "room temperature" value of $T^{*}=1.0$, rather then at lower temperatures. 

It also proves instructive to monitor the position of the first minimum $r_{\text{min}}$ of the radial distribution function as the volume fraction of the system increases. This is reported in Figure \ref{fig:fig4}. As $r_{\text{min}}$ is a measure of the characteristic distance between particles at that particular volume fraction, a $1/\eta^{1/3}$ dependence could be expected. Figure \ref{fig:fig4} show that this behavior is recovered only at large volume fractions, and it is only mildly dependent on temperature. This was to be expected, as the argument leading to the $1/\eta^{1/3}$ dependence is only valid at close packing. Results reported in Fig. \ref{fig:fig4} also supports the initial choice of $r_{\text{cut-off}}=1.4 D$ made for the calculations of $Q_4$ and $Q_6$ in the version with fixed cut-off (see Figure S4 in SI) which is however only appropriate for large $\eta$.
These findings further support the choice of the WCA at $T^{*}=1.0$ as the optimal continuous counterpart of the HS model, and justify the widespread use of this choice in the literature \cite{Royall2024}.

A procedure alternative to isochoric NVT simulations is isobaric NPT simulation. This is frequently exploited in the case of anisotropic shapes \cite{Kolli2014,Kolli2016} and/or interactions \cite{DalCompare2023,Wood2024}, since it is usually more convenient to compute the density rather than the pressure in this case. 
We explicitly tested this alternative (see Figure S6-S8 in SI and discussion therein) and found overlapping results for the equation of state (compare with Figure \ref{fig:fig1}) both for the compression and extension pathways, with very small hysteresis effects.
\subsection{Phase diagram of the WCA fluid}
\label{subsec:phase diagram}
The phase diagram of the WCA fluid was previously studied in Ref. \cite{Ahmed2009}.  Using a variety of different numerical simulations, they were able to pin down a very detailed phase diagram in the temperature $T^{*}$ versus volume fraction $\eta$ plane. 
On the other hand, the proper way of study the phase diagram is via a direct calculation of the coexistence lines \cite{Vega2008}. To this aim, we implemented the direct coexistence study as discussed in Section \ref{subsec:direct} following the prescription reported in Ref. \cite{Vega2008}.
\begin{figure}
    \centering
    \includegraphics[width=1.0\linewidth]{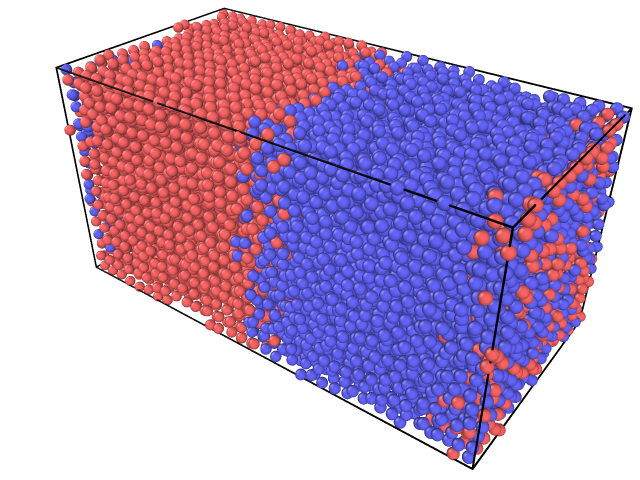}
    \caption{Representative snapshot of a direct coexistence between a gas phase (blue spheres) with a FCC crystal (red spheres) at $T^{*}=0.5$. Here $P_{\text{coex}} \simeq 5.85$, $\rho_{\text{fluid}}=0.76 $ and $\rho_{\text{solid}}=0.80$. }
    \label{fig:fig5}
\end{figure}
Figure \ref{fig:fig5} displays a representative snapshot of an equilibrated direct coexistence between a gas phase (with the corresponding particles colored in blue) and a FCC phase (with the corresponding particles colored in red) as obtained by NPT simulations. The pressure $P D^3/\epsilon$ is only applied along a direction perpendicular to the interface.  
\begin{figure}
    \centering
    \includegraphics[width=1.0\linewidth]{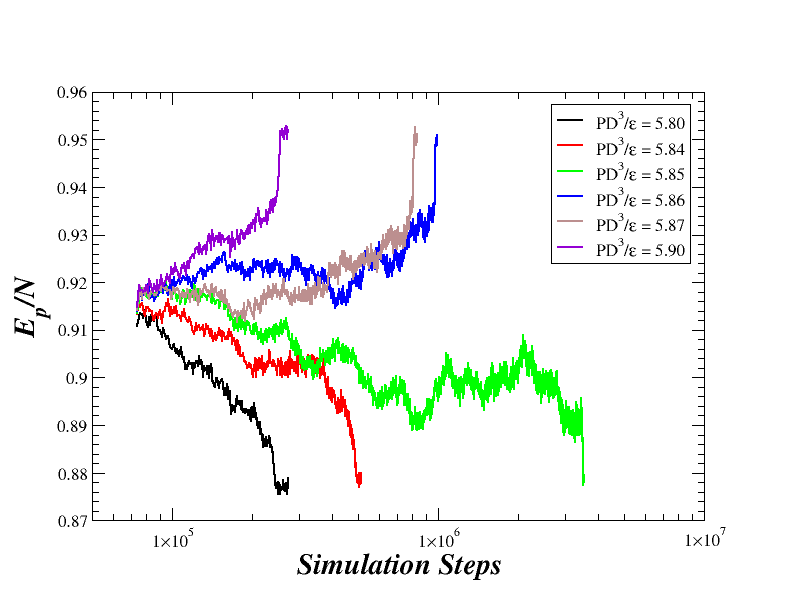}
    \caption{Total potential energy per particle $E_p/N$ as a function of the number of simulation steps, at different applied pressure $P_z D^3/\epsilon$ applied along a direction perpendicular to the interface. Here $T^{*}=0.5$. }
    \label{fig:fig6}
\end{figure}
During each simulation the total potential energy per particle $E_p/N$ is monitored at each selected pressure $P D^3/\epsilon$ and one of two phases are observed to "invade" the other.
If $P<P_{\text{coex}}$ then the gas phase wins, the system melts, and $E/N$ drops.
Conversely, if $P>P_{\text{coex}}$ the solid phase wins, the system crystallizes, and $E/N$ markedly increases. At $P=P_{\text{coex}}$, the two phases coexist as displayed in Figure \ref{fig:fig6}. 

\begin{figure}
    \centering
    \includegraphics[width=1.0\linewidth]{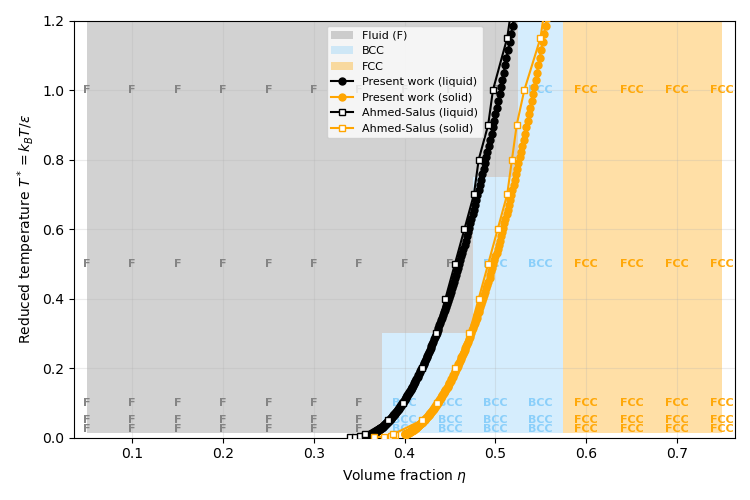}
    \caption{Phase diagram reduced temperature-volume fraction for the WCA potential. Different colors identify different phases. F=Fluid (Gray), BCC=body-centered-cubic (Blue), FCC=face-centered-cubic (Orange). The two lines with thick points are the coexistence lines for the liquid (black) and the solid (orange) phases obtained in the present work. The two thinner point-lines are the results from Ahmed-Salus with the same color coding. In both cases the solid line refers to the FCC crystal (hence the color).}
    \label{fig:fig7}
\end{figure}

This calculation will provide a starting point for the Gibbs-Duhem integration which is then used to track the gas-solid coexistence lines in the temperature $T^{*}$- volume fraction $\eta$ plane, as reported in Figure \ref{fig:fig7} as thick solid lines (black for the gas branch, orange for the solid branch). State points obtained from NVT calculations and classified based on order parameters and radial distribution functions, are also included in the phase diagram. Our results are fully consistent with those reported in Ref. \cite{Ahmed2009} and in the general literature \cite{Royall2024}, thus validating our methods. 
 While there is a general agreement between the two methods, the phase diagram reported in Figure \ref{fig:fig7} highlights the well know fact that the FCC phase is that the most stable one thermodynamically but not necessarily kinetically accessible \cite{Ten1995}. Accordingly, while the coexistence line suggests the FCC crystal to the stable structure for WCA at all considered temperatures, a direct NVT calculation indicates the nucleation of a BCC phase that gradually expands upon cooling.

\subsection{WCA-Yukawa fluid}
\label{subsec:WCA-Yukawa}
Having validated it in the known case of hard/soft-sphere, we apply the same methodology to the case of Yukawa spheres. Our previous results indicate that NVT simulations provides a good description of the phase behavior of the WCA-Yukawa fluid described by Eq.(\ref{sec1:eq5}) which is the system of interest here. We will then probe the effect of varying the Debye wave number $k_D$, that is the screening, and increasing the strength of the interactions by increasing the charge valence $Z$ (henceforth refereed to as "charge"). As anticipated, our aim here is to focus on the interesting regime at low volume fraction and low screening \cite{Hynninen2003,Anop2025}. 

It is important to remark that all present simulations will be performed without Ewald summation, which is expected to be a valid procedure at moderate screening and above, but also to fail at low screening. The question is of course how to quantify this boundary and this point will be tackled further below.

We have used a combination of the WCA and the Yukawa potential, as defined in Eq.(\ref{sec1:eq5}). Following the findings of the WCA fluid, we always worked at $T^{*}=1.0$ to preserve the "HS-like" nature of the WCA potential and change the balance with the Yukawa potential by changing the charge $Z$. Note that the combined potential is similar but slightly different from that used in Ref. \cite{Hynninen2003}.
\begin{figure}[htbp]
   \centering
    \begin{subfigure}[b]{0.48\textwidth}
        \centering
        \includegraphics[width=\linewidth]{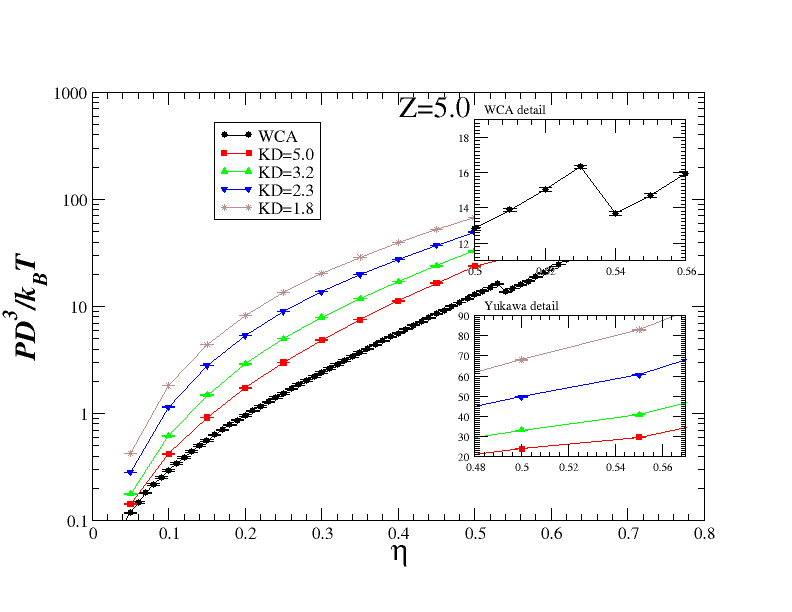}
        \caption{}
        \label{fig:pressure_vs_eta_T1.00_diffKD}
    \end{subfigure}
    \hfill
    \begin{subfigure}[b]{0.48\textwidth}
        \centering
        \includegraphics[width=\linewidth]{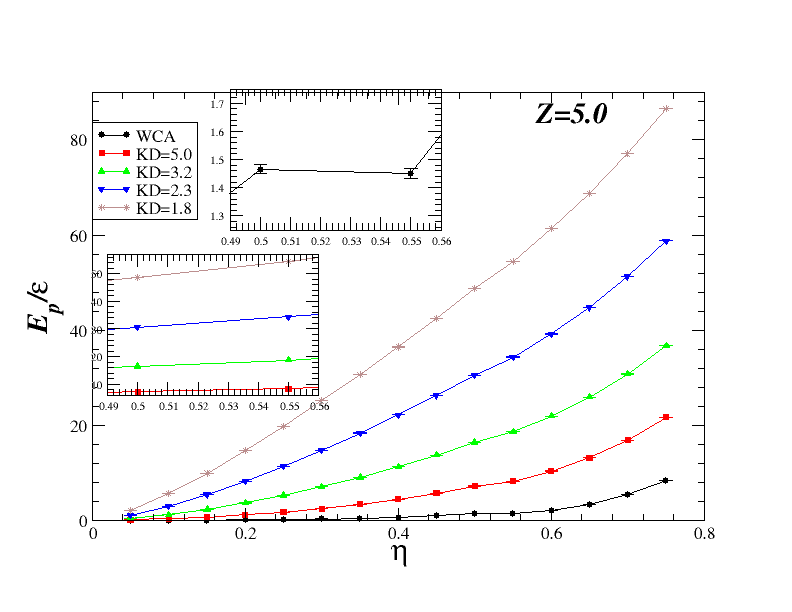}
        \caption{}
        \label{fig:EP_vs_eta_T1.00_diffKD}
    \end{subfigure}
   \caption{(a) $PD^3/k_BT$ as a function of $\eta$ from MD-WCA and from MD-WCA-Yukawa at different $k_D$ with $Z=5.0$ in a semi-logarithmic scale. \textcolor{black}{The two insets magnify the WCA discontinuity region $0.50 \le \eta \le 0.54$, $11 \le PD^3/k_B T \le 19$ and the WCA-Yukawa discontinuity region $0.48 \le \eta \le 0.57$, $20 \le PD^3/k_B T \le 90$}; (b) $E_p/\epsilon$ as a function of $\eta$ from MD-WCA and from MD-WCA-Yukawa at different $k_D$ with $Z=5.0$. \textcolor{black}{The two insets focus on the WCA potential energy discontinuity $0.49 \le \eta \le 0.56$, $1.25 \le E_p/\epsilon \le 1.75$, and on the WCA-Yuwawa potential energy discontinuity $0.49 \le \eta \le 0.56$, $6 \le E_p/\epsilon \le 57$, }}
    \label{fig:fig8}    
\end{figure}
Figure \ref{fig:fig8} (a) reports the equation of state as a function of the volume fraction $\eta$ from MD NVT simulations of the WCA-Yukawa potential Eq.(\ref{sec1:eq5}) at $Z=5.0$ and different $k_D$. Figure \ref{fig:fig8} (b) reports the same information in terms of the potential energy per particle $E_p/N$. The selected values of $k_D$ match those used in the recent work on charged rods \cite{Anop2025} as our aim is indeed to compare the two systems. WCA clearly corresponds to the limit $k_D D \to \infty$ and it is reported as a limit case. As $k_D$ decreases, both the pressure  and the potential energy increase as expected for increasing repulsive forces.  Accordingly, also the discontinuity observed at the freezing transition (see Figure \ref{fig:fig1}) for the WCA case) moves toward lower $\eta$, although this is hardly visible in the scale of Figure \ref{fig:fig8}, thus signaling that the primary effect of the (screened-) charge repulsion is to anticipate the freezing transition to lower densities.
\begin{figure}[htbp]
   \centering
    \begin{subfigure}[b]{0.48\textwidth}
        \centering
        \includegraphics[width=\linewidth]{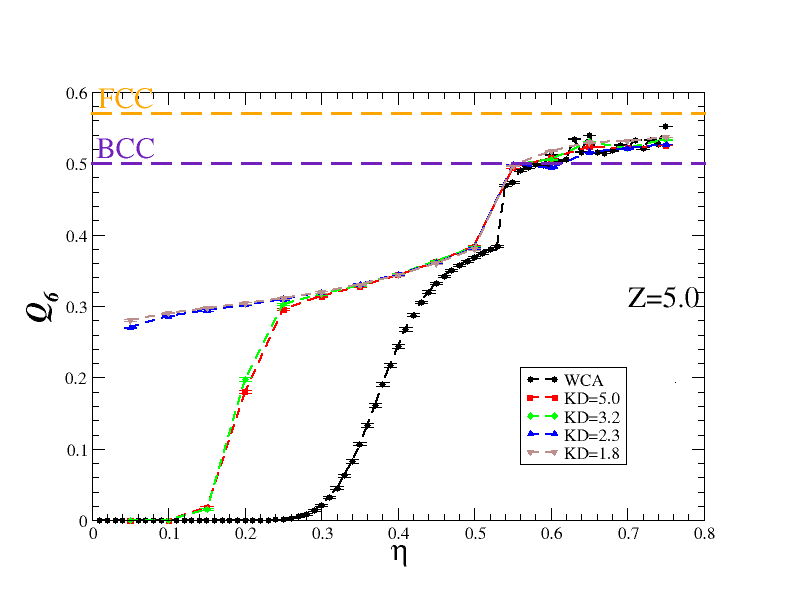}
        \caption{}
        \label{fig:Q6_vs_eta_T1.00_diffKD}
    \end{subfigure}
    \hfill
    \begin{subfigure}[b]{0.48\textwidth}
        \centering
        \includegraphics[width=\linewidth]{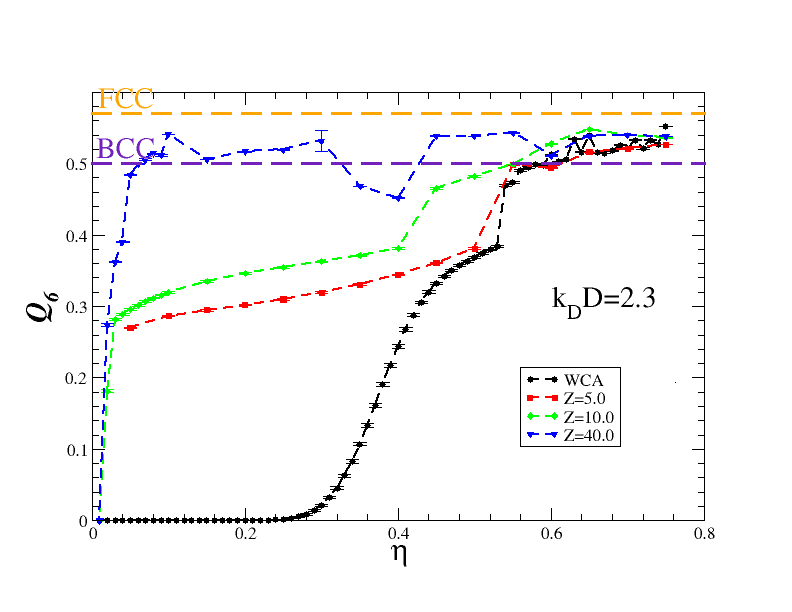}
        \caption{}
        \label{fig:Q6_vs_eta_T1.00_diffz}
    \end{subfigure}
   \caption{(a) $Q_6$ as a function of the volume fraction $\eta$ from NVT-MD simulations of the WCA-Yukawa potential at different screenings $k_D D$ and with fixed charge $Z=5.0$; (b) Same as in (a) but with different charges at fixed screening value $k_D D=2.3$. Both cases are at temperatures $T^{*}=1.0$ and were computed with the method reported in Ref. \cite{Lechner2008}. Limit values for BCC and FCC are highlighted by horizontal dotted lines.}
    \label{fig:fig9}
\end{figure}
As for the WCA fluid, we also computed the bond-orientational order parameters for the WCA-Yukawa system, and the results are reported in Figure \ref{fig:fig9} (a) for $Q_6$ at fixed $Z$ and different valued of $k_D D$, and (b) for $Q_6$, for $k_D=2.3$ and different values of the charge $Z$. In both cases, the result for the WCA fluid is also reported as a reference.

Two main features seem to emerge from this analysis. First, the difference in the low $\eta$ behavior between the different $k_D$ curves and the nearly identical behavior for $\eta$ larger than the putative freezing transition of the WCA fluid. While $k_D D=5$ closely follows the corresponding behavior of WCA, marked differences appears for $k_D D \le 3.2$. This result is in line with that of the equation of state (Figure \ref{fig:fig8} (b)) with the putative freezing transition moving to lower and lower $\eta$ as $k_D D$ decreases.
A second striking feature is the high value of $Q_6$ for high charge $Z=40.0$ and low density. A visual inspection of the corresponding snapshot, indicates a BCC phase starting at $\eta \approx 0.05$ (see SI Fig. S12 and Movie 1) and eventually transforming into a FCC phase at larger values, as discussed below.  
\textcolor{black}{This low density crystal allows marked oscillations of the spheres around their equilibrium positions which is one of the key features for the stability of this particular crystal. The stepwise behavior of $Q_6$ in Figure \ref{fig:fig8}(b) likely reflects that.}
\begin{figure*}[htbp]
    \centering
    \begin{subfigure}[b]{0.48\textwidth}
        \centering
        \includegraphics[width=\linewidth]{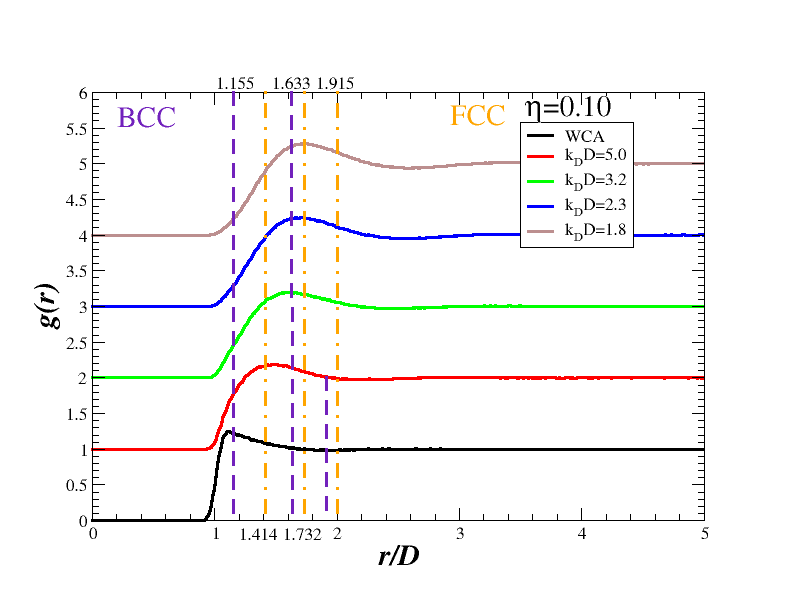}
        \caption{$\eta=0.10$}
        \label{fig:T1_eta010}
    \end{subfigure}
    \hfill
    \begin{subfigure}[b]{0.48\textwidth}
        \centering
        \includegraphics[width=\linewidth]{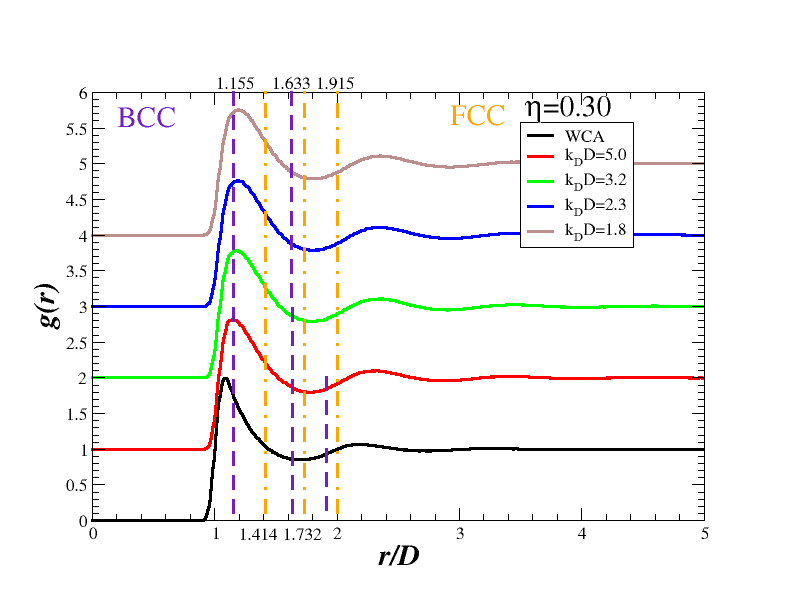}
        \caption{$\eta=0.30$}
        \label{fig:T1_eta030}
    \end{subfigure}
    \vspace{0.5cm}
       \begin{subfigure}[b]{0.48\textwidth}
        \centering
        \includegraphics[width=\linewidth]{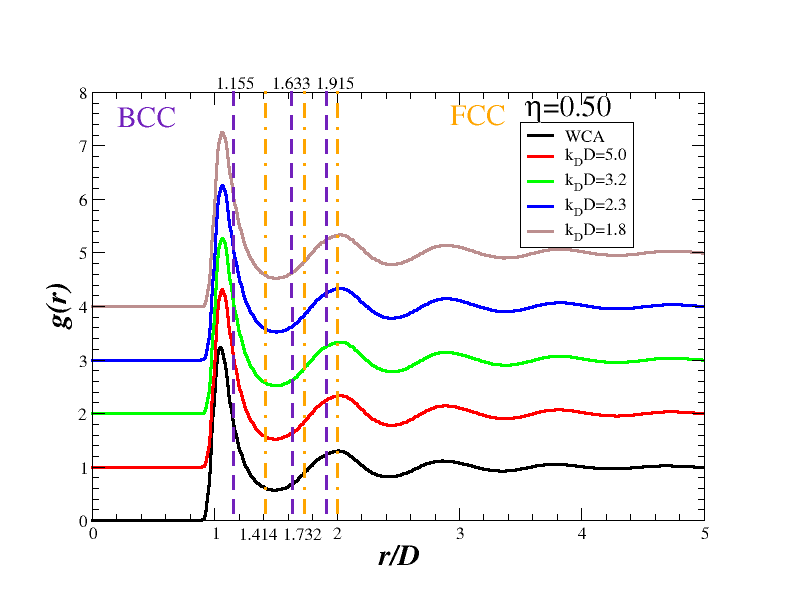}
        \caption{$\eta=0.50$}
        \label{fig:T1_eta050}
    \end{subfigure}
       \begin{subfigure}[b]{0.48\textwidth}
        \centering
        \includegraphics[width=\linewidth]{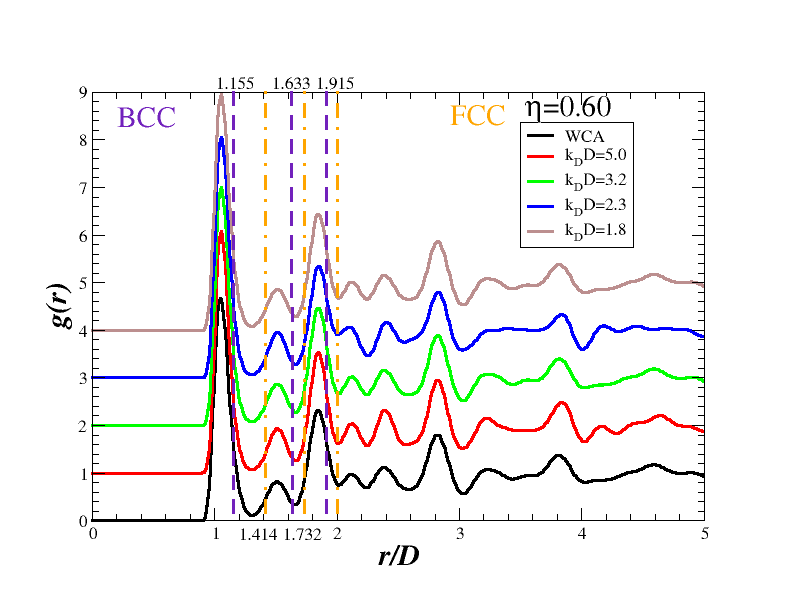}
        \caption{$\eta=0.60$}
        \label{fig:T1_eta060}
    \end{subfigure}
    \vspace{0.5cm}
       \begin{subfigure}[b]{0.48\textwidth}
        \centering
        \includegraphics[width=\linewidth]{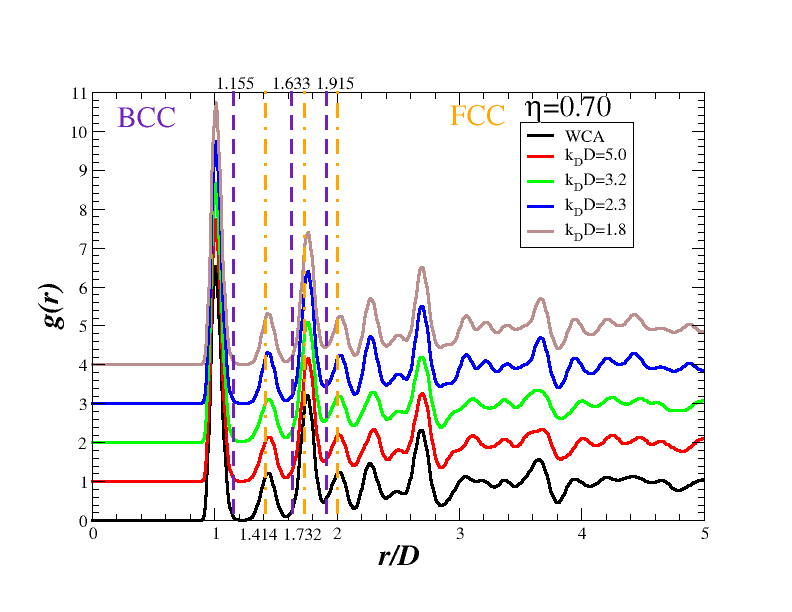}
        \caption{$\eta=0.70$}
        \label{fig:T1_eta070}
    \end{subfigure}
       \begin{subfigure}[b]{0.48\textwidth}
        \centering
        \includegraphics[width=\linewidth]{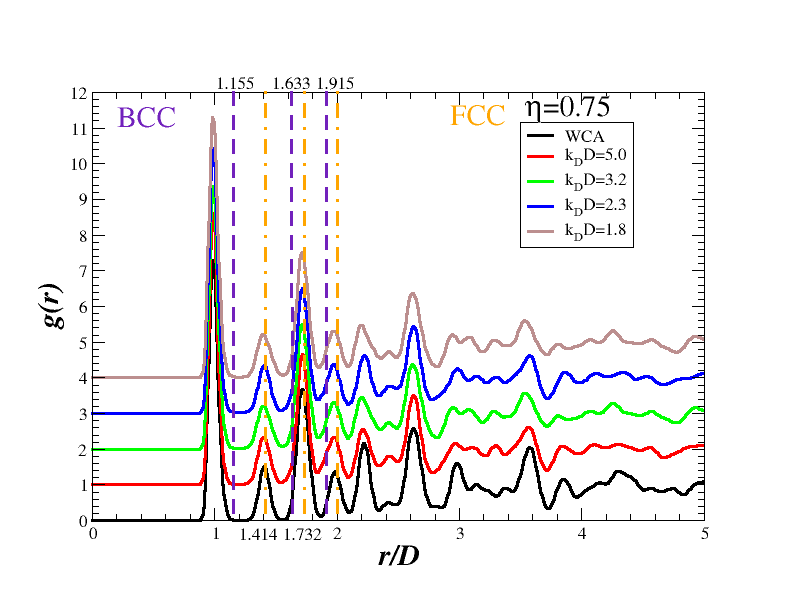}
        \caption{$\eta=0.75$}
        \label{fig:T1_eta075}
    \end{subfigure}
     \caption{Radial distribution function $g(r)$ as a function of $r/D$ for moderate charge $Z=5.0$ and for decreasing Debye wave numbers $k_D D=5.0,3.2,2.3,1.8$. Six different volume fractions are considered (from left to right and from top to bottom): $\eta=0.10,0.30$ in the fluid phase and $\eta=0.50,0.60,0.70.0.75$ crossing the freezing transition. Curves corresponding to different Debye wave numbers are shifted upward for easier visibility. Vertical dotted  and dashed-dotted lines indicate the expected first peaks of a BCC and FCC lattice, respectively.}  
    \hfill
    \label{fig:fig10}
\end{figure*}
Following the same steps discussed in the case of the WCA fluid, we also computed the radial distribution function $g(r)$ for different values of $k_D D$ (i.e. screening) and different value of the volume fraction $\eta$ (i.e. concentration) always for $Z=5.0$. This is reported in Figure \ref{fig:fig10}. The comparison with WCA fluid shows a significant deviation in the fluid phase ($\eta=0.10$ and $\eta=0.30$ top panels) where WCA-Yukawa particles tend to stay more separated from one another compared with WCA particles, especially at low screening, as expected. By contrast, little differences are observed in the transition regime ($\eta=0.50$ and $\eta=0.60$ middle panel) and in the crystal phase ($\eta=0.70$ and $\eta=0.75$ bottom panel), showing that this regime is dominated by packing
irrespective of the screening.
\begin{figure}[htbp]
\label{fig:fig11a}
 \begin{subfigure}[b]{0.48\textwidth}
\centering
\includegraphics[width=\linewidth]{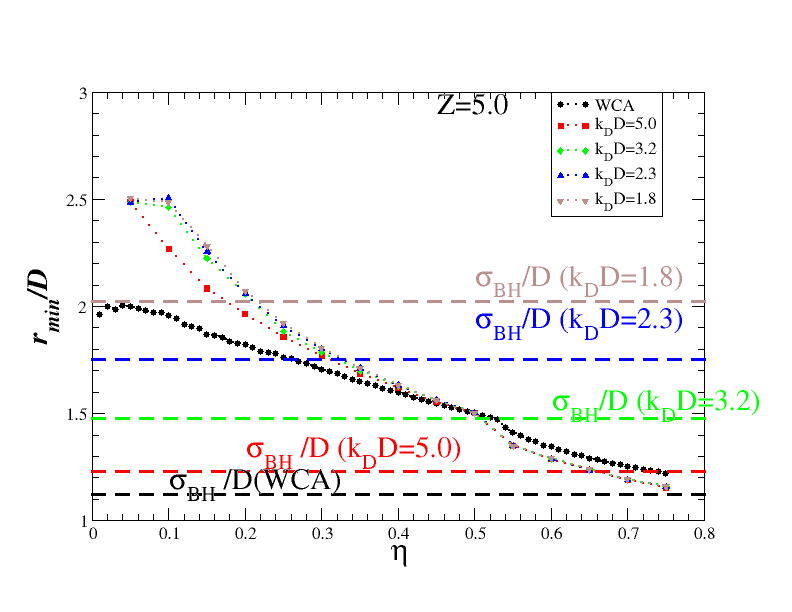} 
 \caption{}
\end{subfigure}
\label{fig:fig11b}
 \begin{subfigure}[b]{0.48\textwidth}
\centering
\includegraphics[width=\linewidth]{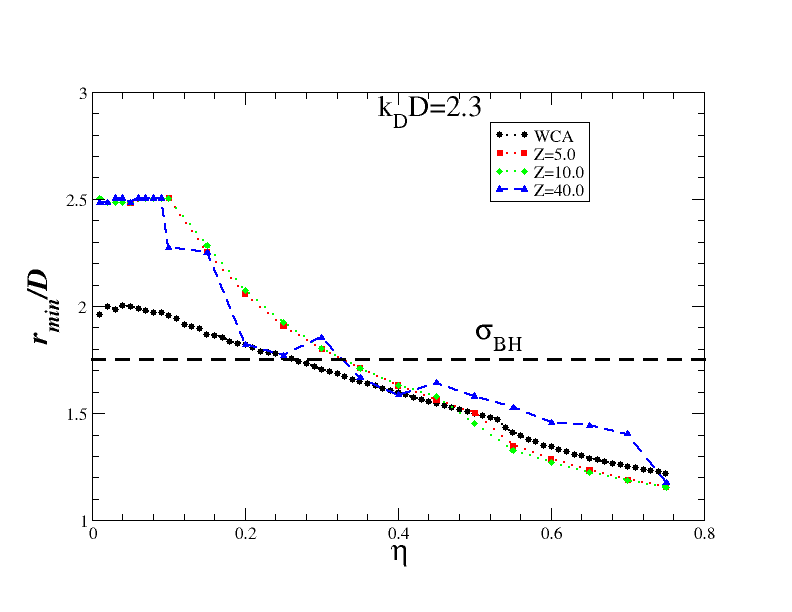} 
 \caption{}
\end{subfigure}
\caption{Average distance $r_{\text{min}}/D$ as a function of the volume fraction $\eta$ (a) for $Z=5.0$ and for different values of the Debye wave number $k_D$; (b) for $k_D D=2.3$ and different values of $Z$. Here  $T^{*}=1.0$. The dashed horizontal lines report the value of the corresponding Barker-Henderson equivalent radius Eq.(\ref{sec1:eq9})}. The WCA results are included for comparison.
\label{fig:fig11}
\end{figure}
Further insights can be obtained from the analysis of the first minimum in the $g(r)$ that can be regarded as a measure of the average distance between different spheres at a specific volume fraction. Here, it is also instructive to compare it with the corresponding Barker-Henderson effective diameter $\sigma_{\text{BH}}$ defined in Eq.\ref{sec1:eq8}. This is reported in Figure \ref{fig:fig11} (a) as a function of the volume fraction $\eta$ and for different values of the Debye wave number $k_D$, at $Z=5.0$. Interestingly, while $r_{\text{rmin}}> \sigma_{BH}$ for essentially all values of the volume fraction $\eta$ in the WCA fluid, in all the WCA-Yuwaka cases there are two regimes:  $r_{\text{min}} > \sigma_{BH}$ up to a volume fraction which depends on $k_D$, and $r_{\text{min}} < \sigma_{BH}$ above this value.
As $\sigma_{BH} \approx 1/k_D D$ coincides with the screening length (see SI Fig. S10), then the crossing marks the value below which the Yuwaka interaction is dominating the phase behavior.
Figure \ref{fig:fig11} (b) reports $r_{\text{min}}/D$ as a function of the volume fraction $\eta$ at fixed $k_D D=2.3$ and for increasing values of the charge $Z$. This confirms that the value of the crossing is largely depending on the screening (i.e. $k_D$) and weakly on the charge $Z$.

\subsection{Phase diagram of the WCA-Yukawa fluid}
\label{subsec:phase diagram wca_yukawa}

\begin{figure}[h!]
    \centering
    \includegraphics[width=1.0\linewidth]{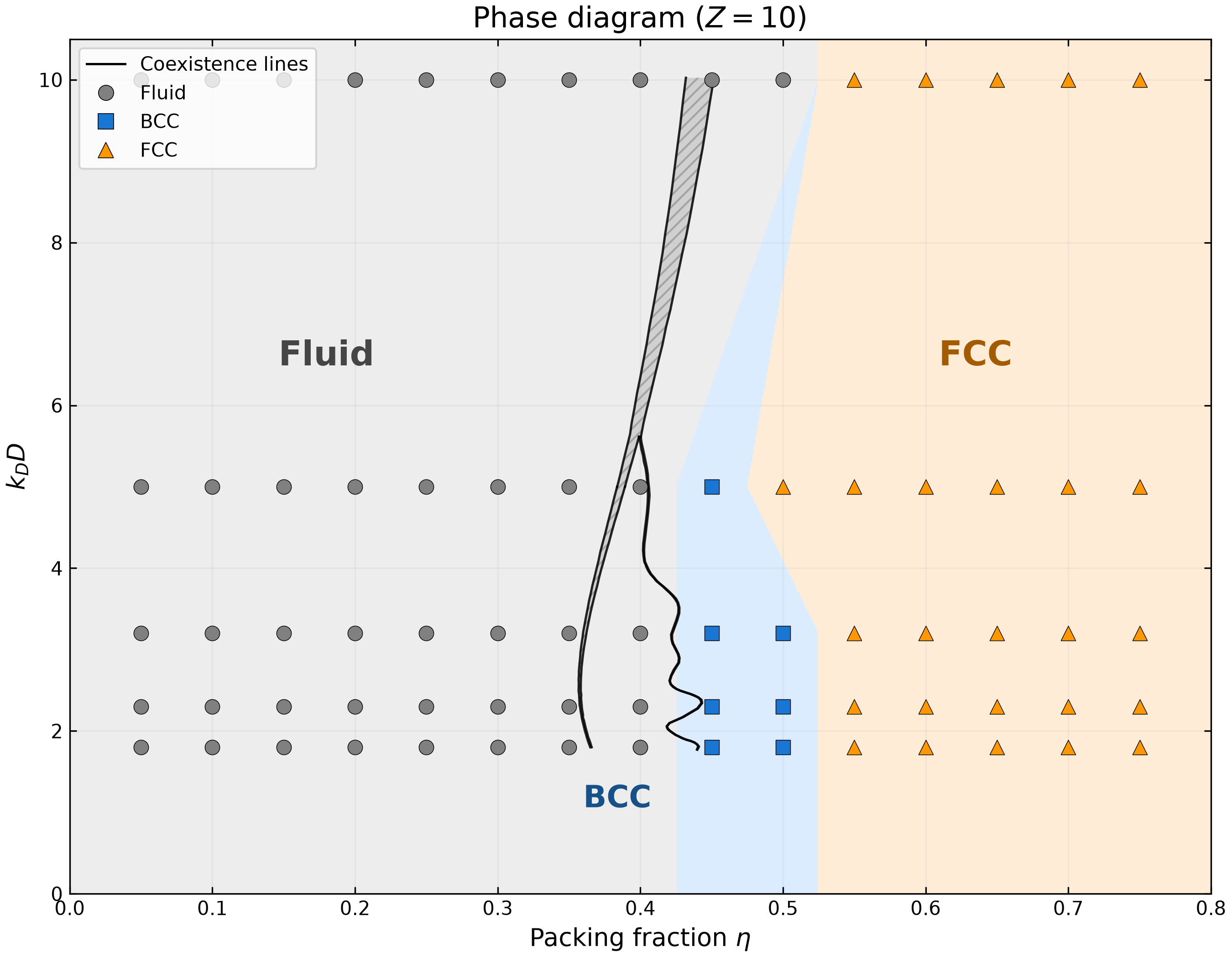}
    \caption{Phase diagram of the WCA-Yukawa fluid in the $k_D D$-$\eta$ plane for $Z=10$ Different colors identify different phases. F=Fluid (Gray), BCC=body-centered-cubic (Blue), FCC=face-centered-cubic (Orange). \textcolor{black}{The gray texture region identifies the Fluid-FCC coexistence until the onset of the BCC phase, and the Fluid-BCC region below it. Note that the BCC-FCC coexistence phase is so thin that it appears as a single line.}}
    \label{fig:fig12}
\end{figure}
The Gibbs-Duhem integration combined with direct coexistence method discussed for the phase diagram of the WCA fluid were also used for the WCA-Yukawa fluid in the case of $Z=10.0$. This is reported in Figure \ref{fig:fig12} along with the single state points obtained via direct NVT simulations. In this latter case, the order parameter $Q_6$, the radial distribution function $g(r)$, as well as the direct visual inspection, were used to classify the state points. The WCA results were also included at $k_D D=10$ for comparison. 

\textcolor{black}{State points  are represented in Figure \ref{fig:fig12} by colored symbols (Fluid=circle, BCC=square, FCC=triangle). The shaded elongated region represents the coexistence phase Fluid-FCC (at high $k_D D$) or Fluid-BCC (at low $k_D D$). The region below the triple point, and on the right of the coexistence region, is the BCC region as predicted by the direct coexistence combined with the Gibbs-Duhem as described Section \ref{subsec:methods} The right hand side of this region is delimited by a wiggly line that marks the transition BCC-FCC. Is is important to stress that this line is actually a coexistence region, akin to the previous one, but it is so thin that it cannot be fully displayed. One striking feature of Figure \ref{fig:fig12} is that the opening of the BCC region in between the Fluid and the FCC phase, albeit qualitatively similar, quantitatively differs in the two methods. This is not surprising, as the two methods measure different events. The Gibbs-Duhem integration displays the predicted thermodynamically stable region, whereas a direct MD simulation might nucleated to a different phase because of the presence of a large nucleation barrier.}

Both methods agree in predicting a slight shift toward lower volume fractions of the freezing transition upon decreasing the screening (i.e. upon decreasing $k_D D$), as well as the appearance of a BCC phase preceding the FCC phase that is always the stable phase at sufficiently large volume fraction. This scenario agrees with previous simulations by Hynninen et al \cite{Hynninen2003} as well as with experimental findings \cite{Russell2015,Leunissen2005}. The Gibbs-Duhem calculation of the coexistence lines predicts the onset of a stable BCC phase for the largest considered value of the screening $k_D D=5$ at $\eta \approx 0.4$.  It also predicts this phase to be always the stable phase at decreasing $k_D D$. 

A comment on the wiggling character of the BCC-FCC transition is in order here.
This behaviour can be mostly ascribed  to the cutoff for the Yukawa interaction and to the BCC and FCC free energy surfaces being almost parallel. As $k_D D$ is lowered, the two crystal structures have neighbour shells entering the cutoff at different values of $k_D D$, thus stabilizing one phase with respect to the other in alternating fashion. This effect is of the order of one hundred of $k_B T$ per particle, but since the free energies are almost degenerate they measurably shift the coexistence densities in the phase diagram. 

While agreeing with this scenario, the NVT results present a shift in the onset of the crystal phase which is not uncommon in these comparisons \cite{Auer2001}, as the kinetic barrier might drive the nucleation process toward a phase which is not the thermodinamically most stable one. Overall, the general agreement between the two calculations and with the experimental finding is gratifying.

A much stronger dependence on the amplitude of the interactions, as represented by the value of $Z$, is observed especially at low screening. At $\eta=0.55$ there is a shift from a nearly all FCC to nearly all BCC arrangement when increasing from $Z=10$ to $Z=40$ with $k_D D=2.3$. Indeed, when $Z=40.0$ the WCA-Yukawa fluid is seen to crystallize to a BCC phase at $\eta \approx 0.05$ when $k_D D=2.3$ and at $\eta \approx 0.03$ when $k_D D=1.8$, that is under a weak screening regime.

\subsection{Limits of the WCA-Yukawa effective potential}
\label{sec:yukawa}
As discussed in Section \ref{sec:models}, the Yukawa potential sets in when $r> \sqrt[6]{2}=1.1224\ldots$. We also know that the Yukawa potential is meaningful if $\Phi_{\text{YUK}}(r)/k_B T \le 1$ being a linear theory. Assuming then, somewhat arbitrarily, that the minimum Debye wavenumber for which the WCA-Yukawa potential is valid is given by the condition $\Phi_{\text{YUK}}(r=1.13)/k_B T = 1$, this yields
$(k_D D)_{\text{min}}\approx 4.86$ for $Z=5.0$ and $(k_D D)_{\text{min}}\approx 8.69$  for $Z=10.0$. Under this condition, essentially all used values for $k_D$ would be outside this range, with the exception of $k_D D =5$ for $Z=5.0$. A large fraction of the potential domain is however in this range. 

\subsection{When is Ewald summation required?}
\label{sec:ewald}
We now address the issue of properly taking into account the long-range nature of the Yukawa potential in the regime of low screening. While the case of the Coulomb potential is a textbook topic \cite{Allen2017}, much less attention has been devoted to the Yukawa potential implicitly assuming Ewald summation to be unnecessary under the ground that screened potential is not long range. Of course, this is true for strong screening but it is not true under the condition of weak screening. While a general theory has been presented \cite{Salin2000} and briefly recalled in \textcolor{black}{SI}, applications are scant \cite{Giacometti2005} and it is not obvious \textit{a priori} under which value of $k_D D$ the long-range nature of the potential starts to appear.

\textcolor{black}{Figure S13 in SI} reports the results of MC simulations with and without Ewald sum for different values of $k_D D$ ranging from $k_D D=5.0$ (strong screening) down to $k_D D=0.5$ (weak screening).
Top panel displays the radial distribution function $g(r)$ as a function of $r/D$ evaluated at $\eta=0.30$ a typical value in the fluid phase and at $\eta=0.60$ a value pertaining to the crystal phase. A deviation between the two results starts appearing below $k_D D=1$, as also confirmed by the calculation of the average potential energy per particle $U^{*}/N=U/N k_B T$ (bottom panel). As our calculations without Ewald summation were confined to the regimes $k_D D \ge 1.8$, we do not expect any major drawback stemming from this approximation. 
\section{Conclusions}
\label{sec:conclusions}
\begin{figure}
    \centering
    \includegraphics[width=1.2\linewidth,trim={1cm 1cm 0 0},clip=true]{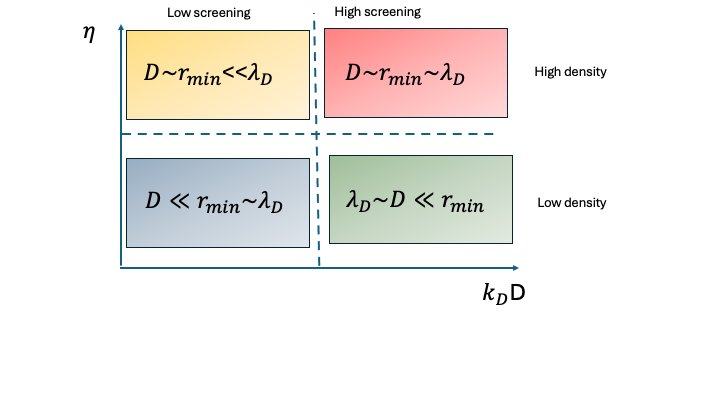}
    \caption{The four different regimes of WCA-Yukawa fluid: (bottom left) Low density and Low screening $D \ll r_{\text{min}} \ll \lambda_D$; (top left) High density and Low screening) $D \approx r_{\text{min}}\ll \lambda_D$; (top right) High density and High screening $D \approx r_{\text{min}} \approx \lambda_D$; (bottom right) Low density and High screening $D \ll r_{\text{min}} \approx \lambda_D$}
    \label{fig:fig13}
\end{figure}
A WCA-Yukawa fluid is formed by charge particles in solutions including counterions and salt whose effect is to screen the charges of the particles. As a result, the effective interactions is still repulsive but short range and with a reduced intensity. In this manuscript, we studied a fluid of $N$ such WCA-Yukawa spheres where the Yukawa repulsion is added to a short range interaction in the form of WCA repulsion.

To this aim, we used both Monte Carlo and Molecular Dynamic simulations, both in the NVT and NPT ensembles, and exploited a variety of order parameters to characterized the phase diagram of the system. These results were then contrasted with the direct calculation of the coexistence lines using Gibbs-Duhem integration and direct coexistence.

We first validated the methodology for a \textcolor{black}{Week-Chandler-Anderson} (WCA) fluid, which is frequently used as a surrogate of hard-spheres fluid. We also studied the corresponding pseudo hard-sphere (PHS) fluid which has similar structure and scopes of the WCA but is expected to be more closely mimicking the behavior of hard-sphere interactions, especially at low temperatures.
Contrary to this expectation, we found the HS phase behavior to be best reproduced at " room temperature" $T^{*}=k_B T/\epsilon=1$ rather than at low temperatures, with the PHS nearly indistinguishable from that. The possibility of assuming an effective diameter was considered but eventually was found to be unnecessary.

We also found that NVT is more convenient compared to NPT both for its simpler interpretability and computational efficiency. In this process, we also compared and contrasted the two different implementations of the bond orientational order parameters $Q_4$ and $Q_6$, namely the original version with a fixed cuff-off distance \cite{Steinhardt1983} and the modified version with fixed number of nearest-neighbors \cite{Lechner2008}. We found the latter much more effective in identifying the freezing transition as well as in discriminating between BCC and FCC symmetries. BCC and FCC are also well distinguished by using the characteristic peak positions in the radial distribution function $g(r)$ as a function of $r$.

When moving to WCA-Yukawa fluids, essentially there are four different regimes as outlined in Figure \ref{fig:fig13}. The first regime is the low density, high screening regime (bottom right panel). Here low density means $r_{\text{min}} \gg D$ and high screening means $\lambda_D \approx D$, so that $D \approx \lambda_D \ll r_{\text{min}}$ in this region, and the behavior is essentially a low density gas of hard(soft)-spheres. Similarly, the second regime is the high density, high screening regime (top right) where $D \approx r_{\text{min}} \approx \lambda_D$ and the system is a crystal whose formation is essentially driven by excluded volume. The third case is the high density low screening regime (top left) where $D \approx r_{\text{min}} \ll \lambda_D$ Coulomb repulsions are strong but confinement effects are stronger, and hence the resulting crystal structures are still mainly driven by entropic effects. The most interesting case is the fourth region (bottom left) of low density and low screening, that is $D \ll r_{\text{min}} \approx \lambda_D$. This is the case where the role of the amplitude of the total potential, plays a role. At "moderate amplitude"  $Z=5.0-10.0$ the system is in a fluid state but becomes a crystal at larger amplitudes $Z=40.0$. Under this condition, essentially the entire range of volume fraction $\eta$ is a Wigner crystal. 
This crystal is stabilized by both energetic and entropic factors. The large distance between molecules decreases the repulsion and hence the energy. At the same time, it increases both the translational and vibrational entropy, thus resulting in an overall lower free energy.

The boundary between the last two considered cases is of particular interest. Imagine starting from a very dilute condition under the weak screening condition ($k_D D=1.8$, so that $D \ll r_{\text{min}} \approx \lambda_D$ at  $Z=40.0$ where the system is in a Wigner crystal state. Upon increasing of the screening (i.e. increasing $k_D D$), there will be a critical value of $k_D$ above which the crystal melts. The same result can be achieved at fixed $k_D$ and upon decreasing the repulsive interaction (i.e. $Z$). As $\sigma_{BH}(k_D) \approx \lambda_D$ for any $k_D$ (see Figure S10 in SI), this result has been highlighted by the analysis of the behavior of $r_{\text{min}}$ reported in Figure \ref{fig:fig11}.

Two additional important points were also raised and discussed. First, we compared the range of considered Debye wave numbers with the requirement of the linearity of the Yukawa effective interactions. Second, we identified the range of screening below which neglecting Ewald summation leads to a significant error. The underlying theory was also briefly reviewed. 

The present study was stimulated by a previous investigation on a similar system \cite{Hynninen2003} as well as by a recent experimental and numerical study on WCA-Yukawa rods \cite{Anop2025}. The arsenal of different techniques tested in this study, as well as the corresponding findings, suggests a re-analysis of the latter case using similar techniques to underscore the dimensional dependence of the various regimes observed here.
At the same time, it would be also interesting to identify possible Wigner glass phases that are expected to be present in the system but require special techniques in order to be identified \cite{Zaccarelli2008}. We plan to address both these problems in a future study.
\section{Supplementary Material}
\label{sec:supplementary}
The Supplementary Information file includes additional details and figures on the methods and results that have been mentioned in the main text but not shown.
In addition, it includes also a movie reporting the entire trajectory in a specific interesting case.
\begin{acknowledgments}
This manuscript is dedicated to the memory of the late Rudolf (Rudi) Podgornik, collaborator and friend, who greatly contributed to the development of this particular field. We are grateful to Francesco Sciortino, Emanuela Zaccarelli, Eric Grelet and Laura Dal Compare for enlightening discussions on the topic. 
\end{acknowledgments}

\section*{Data Availability Statement}
The data that support the findings of this study are available within the article [and its supplementary material].

\bibliography{Laura}

\end{document}